\documentclass[a4paper,11pt]{article}
\pdfoutput=1 
\usepackage{jheppub} 

\usepackage{graphicx}
\usepackage[usenames,dvipsnames]{color}

\usepackage{dcolumn}
\usepackage{bm}

\usepackage{hyperref}
\hypersetup{colorlinks,citecolor= blue,linkcolor= blue, urlcolor=blue}

\usepackage{amsmath}
\usepackage{bbm}
\usepackage{amsfonts}
\usepackage{amssymb}
\usepackage{latexsym}
\usepackage{graphicx}
\usepackage[english]{babel}
\usepackage{multirow}
\usepackage{float}
\usepackage{url}
\usepackage{slashed}
\usepackage{array}
\usepackage{cases}
\usepackage{subfigure}
\usepackage{cancel}

\usepackage{ulem,fancyvrb}
\usepackage{xcolor}

\usepackage{ulem,fancyvrb}

\begin{document}

\title{Probing Millicharged Particles at DarkSHINE}

\author[a]{Changqian Li,}
\author[a]{Zuowei Liu}

\affiliation[a]{Department of Physics, Nanjing University, Nanjing 210093, China}

\emailAdd{changqianli@smail.nju.edu.cn}
\emailAdd{zuoweiliu@nju.edu.cn}

\abstract{We study the sensitivity of DarkSHINE, a proposed electron fixed-target experiment, to millicharged particles (MCPs) through missing-energy and missing-momentum signatures. We consider MCP production both in the tungsten target by primary electrons and in the electromagnetic calorimeter by hard bremsstrahlung photons emitted in the target. We find that electron bremsstrahlung in the tungsten target dominates MCP production for masses below about $120~\mathrm{MeV}$. In this mass range, Compton-like scattering of hard bremsstrahlung photons off atomic electrons in the electromagnetic calorimeter can enhance the signal yield by up to $15\%$ relative to electron bremsstrahlung alone. At higher masses, the dominant contribution comes from invisible decays of vector mesons photoproduced in the electromagnetic calorimeter. We independently calculate the coherent and incoherent vector meson photoproduction cross sections and find discrepancies with previous results for coherent $\rho$ and $\omega$ photoproduction. For exposures of $3\times10^{14}$ and $10^{16}$ electrons on target, DarkSHINE can improve on existing laboratory bounds for MCP masses up to about $4~\mathrm{MeV}$ and $70~\mathrm{MeV}$, probing electric charges down to $10^{-4}\,e$ and $10^{-5}\,e$, respectively.}

\maketitle

\section{Introduction}

In the Standard Model (SM), electric charge is quantized
in units of $e/3$, where $e$ is the proton charge. 
In models beyond the SM, however, new particles can carry
electric charges much smaller than $e$, in which case
they are commonly referred to as millicharged particles (MCPs).
For example, particles charged under a hidden $U(1)$
gauge group can acquire a millicharge through kinetic
mixing between a massless hidden gauge boson
and the SM hypercharge gauge boson
\cite{Holdom:1985ag,Holdom:1986eq,Foot:1991kb}.
Alternatively, St\"uckelberg mass mixing between
the two gauge bosons can generate a millicharge
even when the additional gauge boson is massive
\cite{Kors:2004dx,Cheung:2007ut,Feldman:2007wj}.

MCPs have been extensively studied in accelerator experiments,
stellar evolution, and cosmology
(see, e.g., 
Refs.~\cite{Davidson:2000hf,Jaeckel:2010ni,
Fabbrichesi:2020wbt,Lanfranchi:2020crw,deMontigny:2023qft,Abu-Ajamieh:2026pjl} 
for reviews). 
In the MeV-GeV mass range, fixed-target experiments
have provided some of the most stringent laboratory
constraints on MCPs.
For example, the SLAC mQ~\cite{Prinz:1998ua},
ArgoNeuT~\cite{ArgoNeuT:2019ckq}, and
SENSEI~\cite{SENSEI:2023gie} experiments
have searched for MCPs through the small energy deposits
they induce in downstream detectors.
An alternative approach 
is to search for MCPs via missing energy or missing momentum, 
at NA64~\cite{Gninenko:2018ter,Arefyeva:2022eba}
and at LDMX~\cite{Berlin:2018bsc,Gninenko:2025aek}. 
This approach is particularly advantageous for probing small millicharges, 
since it does not require MCPs to interact in a downstream detector 
and the signal yield scales only quadratically with the millicharge.

DarkSHINE is a proposed electron fixed-target experiment
\cite{DarkSHINE:2022mak,DarkSHINE:2024guq,
Li:2025nny,Yang:2025yvl}
at the Shanghai High Repetition-Rate XFEL and Extreme Light
Facility (SHINE) 
\cite{Wan:2022het,Zhao:2017ood,ZHAO2016720,Zhao:2024rig}.
The high repetition rate of the 8~GeV electron beam
is expected to provide $9\times10^{14}$ electrons on target
(EOT) over three years of data taking. 
This is nearly two orders of magnitude higher than the projected statistics of 
$5\times10^{12}$ EOT adopted in previous sensitivity studies of MCPs at NA64~\cite{Gninenko:2018ter,Arefyeva:2022eba}. 
A future upgrade of DarkSHINE is expected to further increase the number of EOT 
to $10^{16}$~\cite{DarkSHINE:2024guq,Yang:2025yvl}, 
comparable to that envisioned for LDMX~\cite{Berlin:2018bsc,Gninenko:2025aek}. 
DarkSHINE is designed to measure
the momenta of both the incident and recoil electrons
on an event-by-event basis.
The combination of high statistics, precise momentum
measurements, and efficient background rejection
makes DarkSHINE particularly well suited
to probing MCPs with small electric charges.

In this work, we study the sensitivity of DarkSHINE to MCPs. 
We consider MCP production both in the tungsten target 
and in the electromagnetic calorimeter (ECAL). 
In the target, MCP production can be initiated either by primary electrons 
or by secondary positrons/photons, whereas in the ECAL, 
it is initiated by secondary particles. 
Since the tungsten target at DarkSHINE is a thin target, 
with a thickness of $0.1X_0$, where $X_0$ is the radiation length, 
we neglect MCP production by secondary particles in the target 
and consider only bremsstrahlung by primary electrons. 
We adopt the event selection criteria of Ref.~\cite{DarkSHINE:2022mak}, 
requiring exactly one reconstructed electron track before and one after the target, 
with a momentum difference greater than 4 GeV.
A hard secondary positron emerging from the target would typically leave an additional track, 
thereby violating the single-track requirement.
In contrast, a hard secondary photon can traverse the recoil tracker without leaving a track.
We thus consider two MCP production channels in the ECAL 
initiated by hard bremsstrahlung photons emitted in the target, namely 
Compton-like scattering off atomic electrons 
and invisible decays of photoproduced vector mesons.

Previous studies of NA64~\cite{Gninenko:2018ter,Arefyeva:2022eba} 
and LDMX~\cite{Berlin:2018bsc,Gninenko:2025aek} 
have considered electron bremsstrahlung in the target 
for MCP production. 
The contribution from invisible decays of photoproduced vector mesons 
has also been included for NA64 and LDMX~\cite{Arefyeva:2022eba,Gninenko:2025aek}, 
using the vector meson yields obtained in Ref.~\cite{Schuster:2021mlr}. 
We extend these studies in two respects. 
First, we consider MCP production via Compton-like scattering of secondary photons 
off atomic electrons in the ECAL. 
Although the Compton-like scattering has been studied in the thick target 
of an electron beam-dump experiment~\cite{Essig:2024dpa}, 
its contribution to missing-energy searches for MCPs in the ECAL has, 
to our knowledge, not been investigated previously.
We derive an analytical expression for the corresponding
differential cross section and evaluate the signal yield
subject to the missing-energy cut at DarkSHINE.
Second, we independently calculate the coherent
and incoherent photoproduction cross sections for
the three light vector mesons, $\rho$, $\omega$,
and $\phi$.
We find good agreement with Ref.~\cite{Schuster:2021mlr}
for incoherent photoproduction of all three vector
mesons and for coherent $\phi$ photoproduction,
but find discrepancies for coherent $\rho$ and
$\omega$ photoproduction. 
We find that electron bremsstrahlung in the target dominates MCP
production at low masses, although Compton-like scattering in the
ECAL can make an appreciable contribution, enhancing the signal
yield by up to $15\%$ relative to electron bremsstrahlung alone.
As the MCP mass increases, the bremsstrahlung cross
section decreases rapidly, whereas the branching
fraction for $V\to\chi\bar\chi$ remains nearly
independent of $m_\chi$ for $m_\chi\ll m_V/2$.
Consequently, invisible decays of photoproduced vector
mesons become the dominant source of MCPs at higher masses.

We find that DarkSHINE can probe a region of parameter
space unexplored by previous laboratory searches
for MCP masses below about 4 MeV with $3\times10^{14}$ EOT 
(one year running),
reaching electric charges as small as $10^{-4}\,e$. 
With an increased exposure of $10^{16}$ EOT, 
DarkSHINE can extend its reach to MCP masses of about 70 MeV 
and electric charges as small as $10^{-5}\,e$.

The rest of the paper is organized as follows. 
In section~\ref{sec:mcp:production}, 
we introduce the MCP model and discuss the event selection criteria 
and relevant MCP production channels at DarkSHINE.
In section~\ref{sec:mcp:production:target},
we calculate the cross section and signal yield for MCP production 
via electron bremsstrahlung in the tungsten target.
In section~\ref{sec:mcp:production:ecal},
we study MCP production in the ECAL due to hard bremsstrahlung photons, 
including invisible vector meson decay 
and Compton-like scattering. 
We further compare the signal yields from all three production channels considered. 
In section~\ref{sec:results},
we present the projected sensitivity of DarkSHINE to MCPs 
for different exposures and compare it with existing experimental constraints.
Finally, we summarize our findings in section~\ref{sec:summary}.

\section{MCP production at DarkSHINE}
\label{sec:mcp:production}

In this work, we consider a millicharged Dirac fermion $\chi$
with mass $m_\chi$ and electric charge $\epsilon e$,
whose interaction with the SM photon is described by
\begin{equation}
    \mathcal{L}_{\rm int}
    = -\epsilon e A_\mu \bar{\chi}\gamma^\mu\chi,
\end{equation}
where $|\epsilon|\ll 1$.
This low-energy description can be realized in the
decoupling limit of models in which the millicharge
arises from St\"uckelberg mass mixing
\cite{Feldman:2007wj}.
In this limit, the additional gauge boson 
is taken to be sufficiently heavy that its contribution
to MCP production at DarkSHINE is negligible. 
Note that the phenomenology of this scenario can differ
substantially from that of the kinetic mixing scenario,
in which MCPs are accompanied by a massless dark photon.

In electron fixed-target experiments, MCPs can be produced 
through a variety of processes initiated by primary electrons, 
secondary positrons, or secondary photons.
Recently, Ref.~\cite{Essig:2024dpa} considered four  
MCP production mechanisms in electron beam-dump experiments, namely,  
electron bremsstrahlung, 
positron-electron annihilation, 
Compton-like scattering, and 
invisible decays of photoproduced vector mesons. 
Since the tungsten target at DarkSHINE has a thickness
of only $0.1X_0$, MCP production by secondary positrons
and photons within the target is suppressed. 
We therefore consider only bremsstrahlung by primary electrons 
for MCP production in the target. 
However, secondary particles emerging from the target can 
subsequently produce MCPs in the electromagnetic calorimeter (ECAL).

For the MCP search at DarkSHINE, we focus on the
following four event selection criteria proposed in 
Ref.~\cite{DarkSHINE:2022mak}, which require that
(i) exactly one electron track be reconstructed in each
of the tagging and recoil trackers, located upstream and
downstream of the tungsten target, respectively,
(ii) the reconstructed momentum of the incident electron
exceed that of the recoil electron by more than
$4~\mathrm{GeV}$,
(iii) the total energy reconstructed in the ECAL
be less than $2.5~\mathrm{GeV}$, and
(iv) the total energy reconstructed in the hadronic
calorimeter (HCAL) be less than $100~\mathrm{MeV}$.

The two tracking requirements constrain which secondary particles 
emerging from the target can contribute to the MCP signal in the ECAL. 
An energetic secondary positron emerging from the target 
would typically leave an additional track in the recoil tracker, 
thereby violating the single-electron-track requirement. 
A hard bremsstrahlung photon emitted in the target, 
however, can carry away more than \(4~\mathrm{GeV}\) of the incident electron's energy 
and traverse the recoil tracker without leaving a track, 
provided that it does not convert into an electron-positron pair. 
For MCP production in the ECAL, we thus consider two processes initiated 
directly by such photons, namely, Compton-like scattering off atomic electrons 
and invisible decays of photoproduced vector mesons.

For an incident electron energy of $E_0=8~\mathrm{GeV}$,
the ECAL energy cut translates into a missing-energy cut of
\begin{equation}
    E_{\rm miss} \equiv E_0-E_{\rm ECAL}
    > 5.5~\mathrm{GeV},
\end{equation}
where $E_{\rm ECAL}$ is the total energy reconstructed
in the ECAL.
Assuming that the MCPs escape detection and that all
visible energy is reconstructed in the ECAL,
we identify the missing energy with the total energy
carried away by the MCP pair,
$E_{\chi\bar{\chi}}\equiv E_\chi+E_{\bar{\chi}}$.
For MCP production via electron bremsstrahlung in the
target, the momentum difference between the incident
and recoil electrons is approximately equal to
$E_{\chi\bar{\chi}}$.
For both MCP production channels in the ECAL,
this momentum difference is approximately equal to
the energy of the bremsstrahlung photon,
$E_\gamma\geq E_{\chi\bar{\chi}}$.
Thus, for all three production channels, the
missing-energy cut is more stringent than the
missing-momentum cut.
In calculating the signal yields, we explicitly impose
only the missing-energy cut,
\begin{equation}
    E_\chi+E_{\bar{\chi}}>5.5~\mathrm{GeV}.
\end{equation}

Note that the three MCP production channels have
different kinematic reaches in the MCP mass. 
For Compton-like scattering, $\gamma e^-\to e^-\chi\bar{\chi}$, 
off an atomic electron at rest, the MCP mass is kinematically constrained to
$m_\chi \lesssim \sqrt{2m_eE_0}/2 \simeq 45$ MeV. 
Both electron bremsstrahlung and invisible decays of
photoproduced vector mesons can produce MCPs with
substantially larger masses.

\section{MCP production in the target}
\label{sec:mcp:production:target}

\begin{figure}[htbp]
    \centering
    \includegraphics[width=0.44\linewidth]{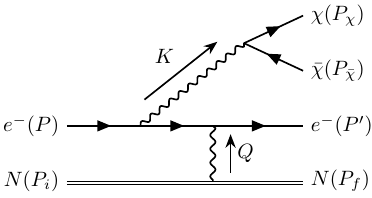}
    \hspace{0.05\linewidth}
    \includegraphics[width=0.44\linewidth]{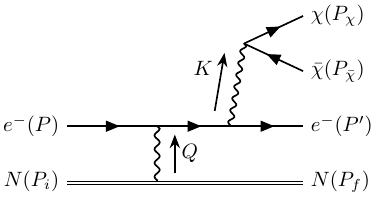}
    \caption{The Feynman diagrams for the electron bremsstrahlung process
    $e^-(P)+N(P_i)\rightarrow e^-(P')+N(P_f)+\chi(P_\chi)+\bar\chi(P_{\bar\chi})$.}
    \label{fig:feynmandiagram:electronbremsstrahlung}
\end{figure}

We first consider MCP production via 
electron bremsstrahlung in the tungsten target,   
$e^-(P)+N(P_i)\rightarrow e^-(P')+N(P_f)+\chi(P_\chi)+\bar\chi(P_{\bar\chi})$, 
where $N$ denotes a tungsten nucleus. 
The corresponding Feynman diagrams are shown in 
Fig.~\ref{fig:feynmandiagram:electronbremsstrahlung}.  
We adopt the following convention throughout the paper:
uppercase letters denote four-momentum
and lowercase letters denote three-momentum.
For the latter,
we use boldface for vectors
and nonbold symbols for their magnitudes.
For example,
for the four-momentum $P^\mu\equiv(E,\mathbf{p})$
of the incident electron,
$p\equiv|\mathbf{p}|$ denotes
the magnitude of the three-momentum.

Following Refs.~\cite{Chu:2018qrm,Arefyeva:2022eba,
Gninenko:2025aek}, we calculate the cross section 
for electron bremsstrahlung using exact four-body kinematics. 
The $2\to4$ process $e^-N\rightarrow e^-N\chi\bar\chi$  
can be decomposed into the production of a timelike virtual photon 
in the $2\to 3$ process $e^-N\to e^-N\gamma^\ast$, 
followed by its decay, $\gamma^\ast\to\chi\bar\chi$. 
At DarkSHINE, MCP production can be probed through missing energy and momentum signatures. 
Since both MCPs escape detection, we integrate over the full phase space of the MCP pair. 
The corresponding differential cross section factorizes as
\cite{Gninenko:2018ter,Liang:2021kgw,Du:2022hms,Li:2024pcp}
\begin{equation}
\frac{d\sigma_{2\rightarrow4}}{dxd\cos\theta}
=
\int
\frac{d\sigma_{2\rightarrow3}}{dxd\cos\theta}
\frac{dK^2}{3\pi K^2}
\epsilon^2\alpha
\sqrt{1-\frac{4m_\chi^2}{K^2}}
\left(
1+
\frac{2m_\chi^2}{K^2}
\right),
\label{eq:decomposition:sigma}
\end{equation}
where
$x=E_k/E$
is the ratio of energy carried away
by the virtual photon,
$\theta$ is the polar angle
of $\mathbf{k}$ relative to
$\mathbf{p}$,
$d\sigma_{2\to3}$ is the differential cross section
for the production of a virtual photon with four-momentum $K$ and 
invariant mass $\sqrt{K^2}$, 
and $\alpha=e^2/(4\pi)$ is the fine structure constant. 
Note that this factorization is exact. 
Next, we follow Refs.~\cite{Liu:2016mqv,Liu:2017htz} to 
compute the $2\rightarrow3$ cross section: 
\begin{equation}
\frac{d\sigma_{2\rightarrow3}}{dxd\cos\theta}
=
\frac{\alpha^3kE}{8M^2pw}
\int_{t_{\min}}^{t_{\max}}
dt
\frac{F(t)^2}{t^2}
\int_0^{2\pi}
\frac{d\phi_q}{2\pi}
\mathcal{A}_{2\rightarrow3},
\label{eq:sigma2to3}
\end{equation}
where
$\mathbf{w}\equiv\mathbf{k}-\mathbf{p}$,
$t(q)=-Q^2=-(P_i-P_f)^2=2M(\sqrt{q^2+M^2}-M)$
with
$\mathbf{q}=\mathbf{p}_i-\mathbf{p}_f=-\mathbf{p}_f$,
$\phi_q$
is the azimuthal angle of
$\mathbf{q}$
relative to $\mathbf{w}$,
and
$F(t)$ is the form factor
accounting for the nuclear form factor
and the atomic form factor.
In our analysis,
we only focus on its elastic component
\cite{Bjorken:2009mm}:
\begin{equation}
F(t)^2
=
Z^2
\left(
\frac{a^2t}{1+a^2t}
\right)^2
\left(
\frac{1}{1+t/d}
\right)^2,
\end{equation}
where 
$a=111Z^{-1/3}/m_e$
and
$d=0.164~\mathrm{GeV}^2\, A^{-2/3}$. 
By defining
$\tilde{s}\equiv(P'+K)^2-m_e^2$,
$\tilde{u}\equiv(P-K)^2-m_e^2$,
$t_2\equiv(P'-P)^2$,
and
$P_a\equiv P_i+P_f$,
the function
$\mathcal{A}_{2\rightarrow3}$
in Eq.~(\ref{eq:sigma2to3})
is
\cite{Liu:2017htz}
\begin{align}
\mathcal{A}_{2\rightarrow3}
\equiv
&
2\frac{\tilde{s}^2+\tilde{u}^2}{\tilde{s}\tilde{u}}P_a^2
-
\frac{8t}{\tilde{s}\tilde{u}}
\left[
(P_a\cdot P)^2
+
(P_a\cdot P')^2
+
\frac{t_2+K^2}{2}P_a^2
\right]
\nonumber\\
&
-
2\frac{(\tilde{s}+\tilde{u})^2}{\tilde{s}^2\tilde{u}^2}
(K^2+2m_e^2)
\left[
-P_a^2t+4
\left(
\frac{\tilde{u}P_a\cdot P+\tilde{s}P_a\cdot P'}{\tilde{s}+\tilde{u}}
\right)^2
\right].
\end{align}

Substituting
Eq.~(\ref{eq:sigma2to3})
into Eq.~(\ref{eq:decomposition:sigma}),
the cross section for
electron bremsstrahlung process
$e^-N\rightarrow e^-N\chi\bar\chi$
is
\begin{align}
\sigma_{2\rightarrow4}
=
\frac{\epsilon^2\alpha^4E}{24\pi M^2 p}
&
\int_{4m_\chi^2}^{E_\mathrm{cm}^2}
\frac{dK^2}{K^2}
\sqrt{1-\frac{4m_\chi^2}{K^2}}
\left(
1+
\frac{2m_\chi^2}{K^2}
\right)
\int_{x_{\min}}^{x_{\max}}
dx
\,
k
\int_0^\pi
d\theta
\,
\sin\theta
\frac{1}{w}
\nonumber\\
&\times
\int_{t_{\min}}^{t_{\max}}
dt
\frac{F(t)^2}{t^2}
\int_0^{2\pi}
\frac{d\phi_q}{2\pi}
\mathcal{A}_{2\rightarrow3},
\label{eq:xsec:2to4:exact}
\end{align}
where
$E_\mathrm{cm}=\sqrt{s}-(m_e+M)$
is the available kinetic energy
in the center-of-mass frame
of the two incoming particles
with $s\equiv(P+P_i)^2=m_e^2+M^2+2ME$,
$x_{\min}=\max\{0.7,\sqrt{K^2}/E\}$,
and
$x_{\max}=(E_k)_{\max}/E$.
Note that
the event selection criteria
in the DarkSHINE experiment
require that the total energy reconstructed in the ECAL
be less than 2.5 GeV
\cite{DarkSHINE:2022mak},
therefore
$E_k>5.5$ GeV and
$x \gtrsim 0.7$.

For given $K^2$ and $E_k$,
we derive the lower limit of $\cos\theta$
from
$(P'+P_f)^2=(P+P_i-K)^2\geq (m_e+M)^2$
as
\begin{equation}
\cos\theta\geq
\frac{M(m_e+E_k-E)+EE_k-K^2/2}{pk}.
\end{equation}

The maximum energy of the virtual photon is
\begin{equation}
(E_k)_{\max}
=
\gamma
\left[
(E_k^0)_{\max}
+
\beta
\sqrt{(E_k^0)_{\max}^2-K^2}
\right],
\label{eq:ekmax}
\end{equation}
where
$(E_k^0)_{\max}=[s+K^2-(m_e+M)^2]/(2\sqrt{s})$
is the maximum energy of 
the virtual photon
in the center-of-mass frame
of the two incoming particles,
$\gamma=(1-\beta^2)^{-1/2}$
is the Lorentz boost factor
from this center-of-mass frame
to the laboratory frame
with
$\beta=p/(E+M)$.

The minimum and maximum values of $t$
are taken at minimum and maximum values
of $q$,
$t_{\min}=t(q_-)$
and
$t_{\max}=t(q_+)$,
where
\begin{equation}
q_\pm
=
\frac{
w\left[
\tilde{u}+2M(E'+E_f)\right]
\pm
(E'+E_f)
\sqrt{\tilde{u}^2+4M\tilde{u}(E'+E_f)+4M^2w^2}
}
{2\left[(E'+E_f)^2-w^2\right]}.
\end{equation}

The signal yield from
$e^-N\rightarrow e^-N\chi\bar\chi$ is
\begin{equation}
N_\mathrm{brem}
=
N_\mathrm{EOT}\times\sigma_{2\rightarrow4}
\times0.1X_0
\times
\frac{N_A}{M_W},
\end{equation}
where
$N_\mathrm{EOT}$ is the number of electrons on target,
$0.1X_0=0.676~\mathrm{g/cm}^2$
is the thickness of the tungsten target of the DarkSHINE,
$N_A=6.022\times10^{23}~\mathrm{mol}^{-1}$
is the Avogadro constant,
and
$M_W=184~$g/mol is the atom mass of tungsten.

\section{MCP photoproduction in the ECAL}
\label{sec:mcp:production:ecal}

We next consider MCP production in the ECAL initiated by 
hard bremsstrahlung photons emitted in the tungsten
target. We consider two channels:   
Compton-like process, 
and invisible decays of photoproduced vector mesons. 
In the Compton-like process, a photon scatters off an atomic
electron in the ECAL to produce an MCP pair, 
$\gamma e^-\to e^-\chi\bar\chi$. 
The vector meson channel proceeds via exclusive photoproduction
of a neutral vector meson $V$ on a nucleus in the ECAL,
followed by the invisible decay $V\to\chi\bar\chi$; 
we consider the three light vector
mesons $V=\rho,\omega,\phi$.

The DarkSHINE ECAL consists of 11 layers of lutetium yttrium
oxyorthosilicate (LYSO) crystals with a total depth of
$44~\mathrm{cm}$ along the beam direction, corresponding to
approximately 39 radiation lengths~\cite{DarkSHINE:2024nvb}.
At the photon energies of interest, the photon mean free path is
$\lambda^{\prime}_\gamma \simeq 9X_0^{\prime}/7\rho'$~\cite{PDG:2024passage}, 
where $X_0^{\prime}\simeq8~\mathrm{g/cm}^2$
and
$\rho'=7.1~\mathrm{g/cm}^3$
are the radiation length and mass density of the LYSO crystal,
respectively.
Note that $\lambda_\gamma'$
is much shorter than the depth of the ECAL.
We thus use $\lambda^{\prime}_\gamma$ 
as the effective target thickness
for both MCP production channels in the ECAL.

Only photons with $E_\gamma>5.5~\mathrm{GeV}\equiv E_\gamma^{\rm min}$ 
can give rise to events that satisfy the missing-energy cut.
We denote by $f_{\rm brem}$ the fraction of incident electrons
that emit such a hard bremsstrahlung photon in the tungsten target.
In the thin-target approximation, we obtain~\cite{PDG:2024passage}
\begin{equation}
    f_{\rm brem}\simeq
    \frac{d}{X_0/\rho_W} \int_{x_{\min}}^1
    dx\,\left(\frac{4}{3x}-\frac{4}{3}+x\right)
    \simeq 3.5\%,
    \label{eq:ecal-fbrem}
\end{equation}
where 
$\rho_W=19~\mathrm{g/cm}^3$
and
$d=0.1X_0/\rho_W$ are the mass density
and thickness of the tungsten
target, $x=E_\gamma/E_0$, and
$x_{\min} \simeq 0.7$.
Note that our calculation of $f_{\rm brem}$ using the thin-target approximation 
is in good agreement with that obtained in Ref.~\cite{Schuster:2021mlr}.
We thus expect
$N_\gamma\simeq N_{\rm EOT}f_{\rm brem}$ hard photons to
reach the ECAL for $N_{\rm EOT}$ electrons incident on the tungsten target. 
The mean photon energy above this threshold is
$\langle E_\gamma\rangle\simeq6.7~\mathrm{GeV}$.
For both channels, we evaluate the MCP production probabilities
at a representative photon energy of $E_\gamma=7~\mathrm{GeV}$,
following Ref.~\cite{Schuster:2021mlr}.

\subsection{Invisible vector meson decay}

We first calculate MCP production 
from invisible vector meson decay,
where the vector mesons
are produced in the ECAL
via exclusive photoproduction. 
The expected yield of
the vector meson $V$
in the ECAL through exclusive photoproduction 
is $N_V={N_\gamma} p_V$
\cite{Schuster:2021mlr},
where 
$p_V$ is the probability that 
the photon undergoes an exclusive photoproduction process
in the ECAL.
The probability $p_V$ takes the form
\cite{Schuster:2021mlr}
\begin{equation}
p_V
=
\frac{\lambda_\gamma'\rho'\sigma_0^Vf_\mathrm{nuc}^V}{m_p},
\end{equation}
where $\sigma_0^V$
is the cross section for exclusive photoproduction
on a single nucleon,
and
$f_\mathrm{nuc}^V$ is an order-one correction factor. 
For an incoming photon with an average energy 
of $E_\gamma=7$ GeV,
$\sigma_0^\rho=14.6~\mu$b,
$\sigma_0^\omega=1.63~\mu$b,
and
$\sigma_0^\phi=0.460~\mu$b
\cite{Laget:2000gj}.
Following Ref.~\cite{Schuster:2021mlr},
the factor $f_\mathrm{nuc}^V$
can be decomposed into the contribution from
coherent and incoherent processes:
$f_\mathrm{nuc}^V=f_\mathrm{coh}^V+f_\mathrm{inc}^V$,
where
$f_\mathrm{coh,inc}^V=\sigma_\mathrm{coh,inc}^V/A\sigma_0^V$
with $A$ being the mass number and
$\sigma_\mathrm{coh,inc}^V$ being the cross section
for photoproduction of a vector meson $V$
on a nucleus.
The coherent and incoherent differential cross sections are
\cite{Schuster:2021mlr}
\begin{align}
\frac{d\sigma_\mathrm{coh}^V}{dt}
=&
\left.
\frac{d\sigma_0^V}{dt}
\right|_{\theta=0}
\left|
\int
d^2b
\,
dz
\,
e^{i(\mathbf{q}_T\cdot\mathbf{b}+q_\parallel z)}
n(b,z)
\exp
\left[
-
\frac{\sigma_V}{2}
(1-i\alpha_V)
\int_z^\infty
dz'
\,
n(b,z')
\right]
\right|^2,
\\
\frac{d\sigma_\mathrm{inc}^V}{dt}
=&
\frac{d\sigma_0^V}{dt}
\int
d^2b
\,
dz
\,
n(b,z)
\exp
\left[
-\sigma_V
\int_z^\infty
dz'
\,
n(b,z')
\right]
\nonumber\\
&\times
\left|
1-
\int_{-\infty}^z
dz''
\,
n(b,z'')
\frac{\sigma_V}{2}
(1-i\alpha_V)
e^{iq_\parallel(z''-z)}
\exp
\left[
-\frac{\sigma_V}{2}
(1-i\alpha_V)
\int_{z''}^z
dz'''
\,
n(b,z''')
\right]
\right|^2,
\end{align}
where 
$(d\sigma_0^V/dt)|_{\theta=0}$
is the forward differential cross section
for photoproduction of $V$ off a single nucleon,
$n(b,z)$ is the nucleon number density,
$\mathbf{q}_T$ and $q_\parallel=m_V^2/2E_\gamma$ are
the transverse and longitudinal momentum transfer,
$t\approx-(\mathbf{q}_T^2+q_\parallel^2)$,
$\sigma_V$ is the total scattering cross section
of $V$ on nucleons,
and $\alpha_V$ is the ratio of 
the real to the imaginary part
of the $V$-nucleon scattering amplitude.
Measurements of
$d\sigma_0^V/dt$ indicate that
$d\sigma_0^V/dt\propto e^{-B_V|t|}$
\cite{Schuster:2021mlr},
where
$B_\rho=6.4~\mathrm{GeV}^{-2}$
\cite{CLAS:2001zxv},
$B_\omega=5.4~\mathrm{GeV}^{-2}$
\cite{CLAS:2002cdi},
and
$B_\phi=3.0~\mathrm{GeV}^{-2}$
\cite{CLAS:2013jlg,Dey:2014tfa}. 
We adopt the Woods-Saxon distribution
for the nucleon number density
normalized to $A$
\cite{Chudakov:2015msa}:
\begin{equation}
n(r)
\propto
\frac{1}{1+e^{(r-c)/a}},
\end{equation}
where
$c=1.12A^{1/3}$ fm
and
$a=0.545$ fm.
The values of $\sigma_V$ and $\alpha_V$
given by Model I of Ref.~\cite{Bauer:1977iq} are
\begin{alignat}{3}
\sigma_\rho
&=
\sigma_\omega
=
20.8
\left(
1+0.766/\sqrt{p/1~\mathrm{GeV}}
\right)
~\mathrm{mb},
&\quad
\sigma_\phi&=12~\mathrm{mb},
\\
\alpha_\rho&=\alpha_\omega
=
-0.766/\left(\sqrt{p/1~\mathrm{GeV}}+0.766\right),
&\quad
\alpha_\phi&=0,
\label{eq:alphaV}
\end{alignat}
where
$p$ is the magnitude of the three-momentum of $V$.
Note that the expressions for $\alpha_\rho$ and
$\alpha_\omega$ in Eq.~(4.5a) of Ref.~\cite{Bauer:1977iq}
are missing a minus sign, which we have restored
in Eq.~(\ref{eq:alphaV});  
see also Ref.~\cite{Effenberger:1999wlg}.

\begin{figure}[htbp]
    \centering
    \includegraphics[width=0.5\linewidth]{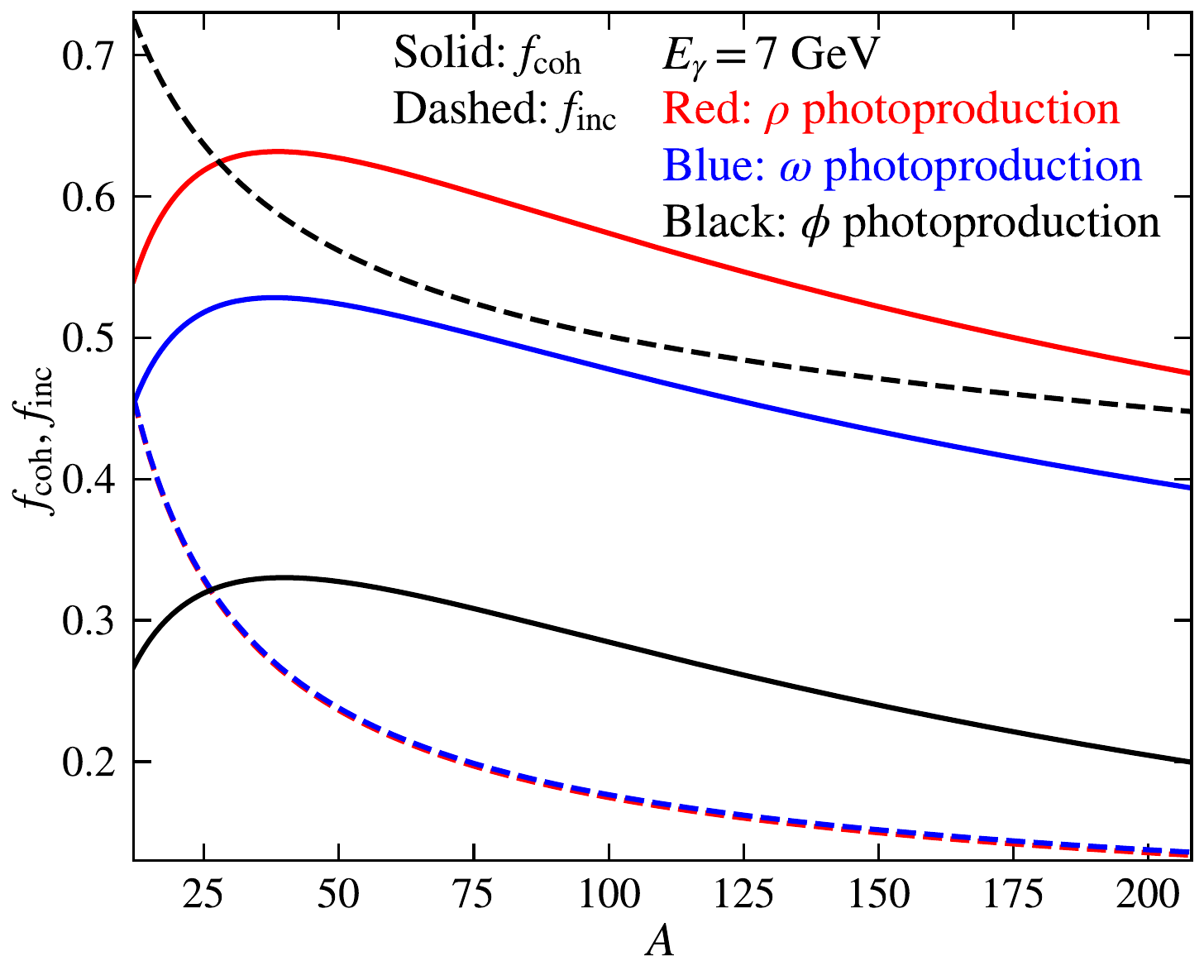}
    \caption{Values of $f_\mathrm{coh}$ (solid curves)
    and $f_\mathrm{inc}$ (dashed curves)
    for $\rho$ (red), $\omega$ (blue), and $\phi$ (black)
    photoproduction at $E_\gamma=7~\mathrm{GeV}$.    }
    \label{fig:fcohandfinc}
\end{figure}

Fig.~\ref{fig:fcohandfinc} shows $f_\mathrm{coh}$ (solid curves)
and $f_\mathrm{inc}$ (dashed curves)
for vector meson photoproduction at $E_\gamma=7~\mathrm{GeV}$.
The red, blue, and black curves correspond to
$V=\rho$, $\omega$, and $\phi$, respectively. 
Note that our results agree with those of
Ref.~\cite{Schuster:2021mlr} 
for all three $f_\mathrm{inc}$ curves 
and for the $f_\mathrm{coh}$ curve in the $\phi$ case. 
However, we find discrepancies in  
the other two $f_\mathrm{coh}$ curves: 
for the $\rho$ case, 
our results are larger for light nuclei
and smaller for heavy nuclei; 
for the $\omega$ case, our results are always smaller.

For the vector meson photoproduction
on $\mathrm{Lu_{1.8}Y_{0.2}SiO_5}$,
we calculate the mass-fraction-weighted average
of $f_\mathrm{nuc}^V$
over the four constituent elements.
The resulting nuclear correction factors are
$f_\mathrm{nuc}^\rho=0.73$,
$f_\mathrm{nuc}^\omega=0.64$,
and
$f_\mathrm{nuc}^\phi=0.76$,
with
corresponding photoproduction probabilities of
$p_\rho=6.53\times10^{-5}$,
$p_\omega=6.42\times10^{-6}$,
and
$p_\phi=2.14\times10^{-6}$.

The expected signal yield from the invisible decay
of a vector meson into a pair of MCPs is
\cite{Gninenko:2025aek}
\begin{equation}
N_{V\rightarrow\chi\bar\chi}
\simeq
N_V\times\mathrm{Br}(V\rightarrow\chi\bar\chi),
\end{equation}
where
$\mathrm{Br}(V\rightarrow\chi\bar\chi)$
is the invisible branching ratio of vector meson
associated with MCP scenario,
which is given by
\cite{Gninenko:2025aek}
\begin{equation}
\mathrm{Br}(V\rightarrow\chi\bar\chi)
\simeq
\epsilon^2\times\mathrm{Br}(V\rightarrow e^+e^-)
\times(1+2m_\chi^2/m_V^2)(1-4m_\chi^2/m_V^2)^{1/2},
\end{equation}
where
$\mathrm{Br}(\rho\rightarrow e^+e^-)=4.72\times10^{-5}$,
$\mathrm{Br}(\omega\rightarrow e^+e^-)=7.41\times10^{-5}$,
and
$\mathrm{Br}(\phi\rightarrow e^+e^-)=2.96\times10^{-4}$
\cite{ParticleDataGroup:2024cfk}.

\subsection{Compton-like scattering}

We next calculate the signal yield from Compton-like scattering 
of hard bremsstrahlung photons off atomic electrons in the ECAL, 
${\gamma e^-\to e^-\chi\bar\chi}$.
The probability for a hard photon to produce an MCP pair via 
this process is 
\begin{equation}
p_C
=
\lambda_\gamma'n_e\sigma_C,
\end{equation}
where 
$n_e$ is the electron number density in the ECAL, and 
$\sigma_C$ is the cross section for  
the Compton-like process in the ECAL subject to the missing energy cut.
Thus, we have 
\begin{equation}
\sigma_C
=
\frac{\epsilon^2\alpha^3}{3m_eE_\gamma^2}
\int_0^{E_\gamma-5.5~\mathrm{GeV}}
dT
\int_{2m_\chi^2/(m_eE_\gamma)}^{v_{\max}(T)}
\frac{dv}{v}
\left(1+\frac{m_\chi^2}{m_eE_\gamma v}\right)
\sqrt{1-\frac{2m_\chi^2}{m_eE_\gamma v}}
\mathcal{K}, 
\end{equation}
where
$T$ is the recoil energy of the electron,
$v$ is a dimensionless variable
with $v_{\max}(T)=2T/(\sqrt{T^2+2m_eT}+T)-T/E_\gamma$,
and
\begin{equation}
\mathcal{K}=
z+
\frac{1}{z}
+
(v+\eta)\left[
\frac{\eta(1-z)^2}{z^2}
-
\frac{2\tau}{z}
\right],
\end{equation}
where
$\tau=T/E_\gamma$,
$\eta=m_e/E_\gamma$,
and
$z=1-\tau-v$. 
The expected signal yield
from the Compton-like process
$e^-\gamma\rightarrow e^-\chi\bar\chi$
is then $N_C=N_\gamma p_C$.

\begin{figure}[htbp]
    \centering
    \includegraphics[width=0.5\linewidth]{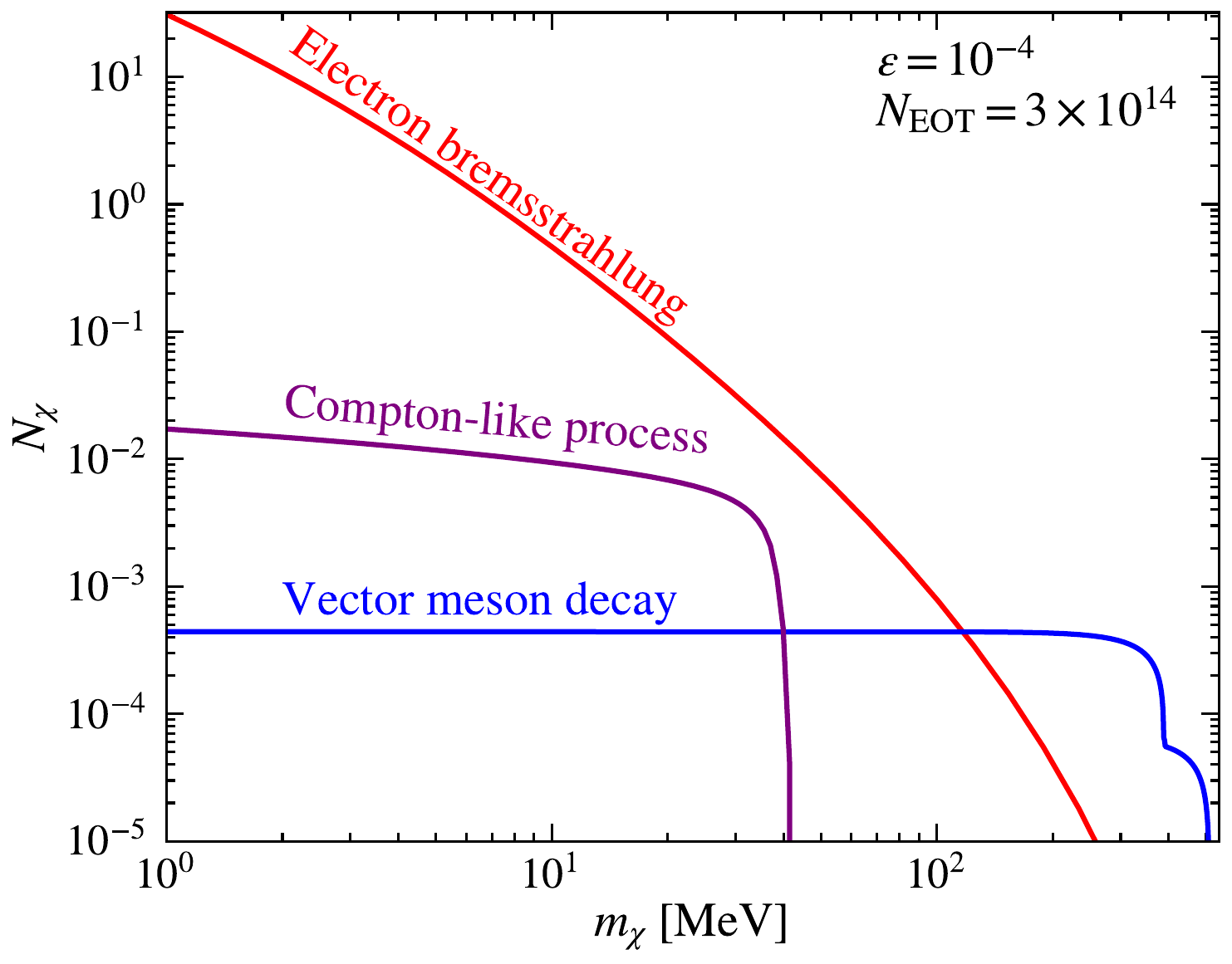}
    \caption{Expected signal yields
    for MCP production from
    electron bremsstrahlung in the target
    (red),
    invisible vector meson decay (blue)
    and Compton-like process (purple)
    in the ECAL,
    where we fix $\epsilon=10^{-4}$
    and
    $N_\mathrm{EOT}=3\times10^{14}$.}
    \label{fig:signalyield}
\end{figure}

In Fig.~\ref{fig:signalyield}, 
we compare the expected signal yields 
from the three MCP production channels 
for $\epsilon=10^{-4}$ and
$N_\mathrm{EOT}=3\times10^{14}$.
We find that electron bremsstrahlung in the target
dominates the signal yield for $m_\chi\lesssim120$ MeV, 
whereas invisible decays of photoproduced vector mesons in the ECAL
dominate for $m_\chi\gtrsim120$ MeV. 
The signal yield from Compton-like scattering in the ECAL
is smaller than that from electron bremsstrahlung in the target
throughout the mass range considered; 
the ratio of the former to the latter reaches a maximum of
about $15\%$ at $m_\chi\simeq33~\mathrm{MeV}$.

\section{Results}
\label{sec:results}

\begin{figure}[htbp]
    \centering
    \includegraphics[width=0.7\linewidth]{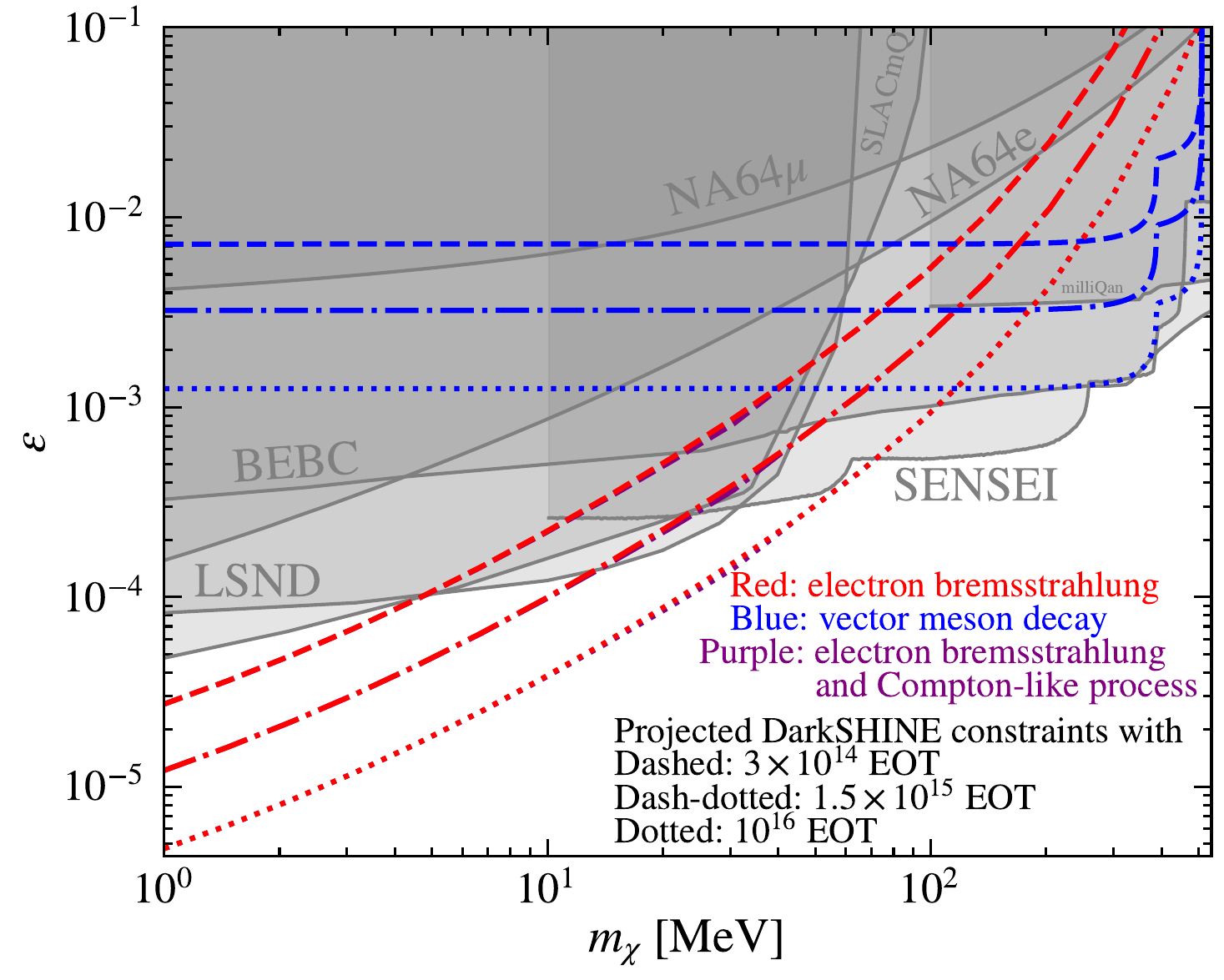}
    \caption{Projected DarkSHINE constraints on MCPs.
The dashed, dash-dotted, and dotted curves correspond to
exposures of $3\times10^{14}$, $1.5\times10^{15}$,
and $10^{16}$ EOT, respectively.
The red curves show the projected constraints from MCP production
via electron bremsstrahlung,
the blue curves show those from invisible vector meson decays,
and the purple curves show those from
electron bremsstrahlung and the Compton-like process.
Also shown for comparison are existing constraints from
NA64e ($9.37\times10^{11}$ EOT),
NA64$\mu$ ($1.98\times10^{10}$ MOT),
LSND~\cite{Magill:2018tbb},
BEBC~\cite{Marocco:2020dqu},
SLAC mQ~\cite{Arefyeva:2022eba},
SENSEI~\cite{SENSEI:2023gie},
and
milliQan~\cite{Alcott:2025rxn}.
Note that we compute 
the constraints from NA64e and NA64$\mu$, 
following Ref.~\cite{Gninenko:2018ter}.}
    \label{fig:constriants:mcp}
\end{figure}

Ref.~\cite{DarkSHINE:2022mak} analyzed DarkSHINE's 
sensitivity to dark photons and found 
$0.015$ expected background events
with $3\times10^{14}$ EOT, this then yields 
a 90\% CL upper bound on the signal events as 2.314. 
Since the expected background is small,
we will ignore the background in our analysis 
and require $N_\chi < 2.3$ to obtain 
the 90\% CL upper limit on MCP events, 
where the detection efficiency is set to be unity.
In Fig.~\ref{fig:constriants:mcp}, we present the projected
sensitivity of DarkSHINE to MCPs for three different exposures,
$3\times10^{14}$, $1.5\times10^{15}$, and $10^{16}$ EOT,
represented by the dashed, dash-dotted, and dotted curves,
respectively.
The red curves are obtained 
from electron bremsstrahlung in the target,
the blue curves are derived from
invisible decays of vector mesons photoproduced in the ECAL,
and the purple curves
are calculated
by combining the signal yields
from electron bremsstrahlung in the target
and Compton-like scattering in the ECAL.

We find that DarkSHINE can probe MCP parameter space
for $m_\chi\lesssim4$ MeV with $3\times10^{14}$ EOT 
reaching electric charges as small as $10^{-4}\,e$. 
With an increased exposure of $10^{16}$ EOT, 
DarkSHINE can extend its reach to MCP masses of about 70 MeV 
and electric charges as small as $10^{-5}\,e$. 
In this mass range, electron bremsstrahlung in the target
dominates MCP production, with Compton-like scattering in the ECAL
accounting for at most $\sim$13\% of the total MCP yield.
For $m_\chi\gtrsim120~\mathrm{MeV}$, invisible decays of
photoproduced vector mesons in the ECAL become the dominant
source of MCPs.
Although the projected sensitivity in this mass range falls short
of existing laboratory bounds even with $10^{16}$ EOT,
the inclusion of this channel significantly enhances
the sensitivity of DarkSHINE to heavier MCPs.

\section{Summary}
\label{sec:summary}

In this work, we have studied the sensitivity of DarkSHINE to MCPs
through missing-energy and missing-momentum signatures.
In addition to electron bremsstrahlung in the tungsten target,
we have considered two MCP production channels in the ECAL
initiated by hard bremsstrahlung photons from the target:
Compton-like scattering off atomic electrons and invisible decays
of photoproduced vector mesons.
We have also revisited the calculation of coherent and incoherent
vector meson photoproduction and found some discrepancies with
previous results for coherent $\rho$ and $\omega$ photoproduction.

We find that electron bremsstrahlung in the target dominates MCP
production for $m_\chi\lesssim120~\mathrm{MeV}$.
Compton-like scattering in the ECAL can nevertheless make an
appreciable contribution, enhancing the signal yield relative to
electron bremsstrahlung alone by up to $15\%$ at
$m_\chi\simeq33~\mathrm{MeV}$.
For $m_\chi\gtrsim120~\mathrm{MeV}$, invisible decays of
photoproduced vector mesons become the dominant source of MCPs,
significantly enhancing the sensitivity of DarkSHINE to heavier MCPs.

With $3\times10^{14}$ EOT, corresponding to one year of data taking,
DarkSHINE can improve on existing laboratory bounds for
$m_\chi\lesssim4~\mathrm{MeV}$, reaching electric charges as small as
$10^{-4}\,e$.
Increasing the exposure to $10^{16}$ EOT extends the reach to
MCP masses of about $70~\mathrm{MeV}$ and electric charges
as small as $10^{-5}\,e$.

\begin{acknowledgments}
We thank Shu Li for insightful discussions and correspondence. 
\end{acknowledgments}

\normalem
\bibliography{ref.bib}{}

@Article{	  PDG:2024passage,
  author	= {Navas, S. and others},
  collaboration	= {Particle Data Group},
  title		= {Review of Particle Physics},
  journal	= {Phys. Rev. D},
  volume	= {110},
  number	= {3},
  pages		= {030001},
  year		= {2024},
  doi		= {10.1103/PhysRevD.110.030001},
  note		= {Sec.~34, ``Passage of Particles Through Matter,''
		  Eqs.~(34.29)--(34.32)}
}

@Article{	  Chu:2018qrm,
  author	= "Chu, Xiaoyong and Pradler, Josef and Semmelrock, Lukas",
  title		= "{Light dark states with electromagnetic form factors}",
  eprint	= "1811.04095",
  archiveprefix	= "arXiv",
  primaryclass	= "hep-ph",
  doi		= "10.1103/PhysRevD.99.015040",
  journal	= "Phys. Rev. D",
  volume	= "99",
  number	= "1",
  pages		= "015040",
  year		= "2019"
}

@Article{	  ZHAO2016720,
  title		= {Two-beam based two-stage EEHG-FEL for coherent hard X-ray
		  generation},
  journal	= {Science Bulletin},
  volume	= {61},
  number	= {9},
  pages		= {720-727},
  year		= {2016},
  issn		= {2095-9273},
  doi		= {https://doi.org/10.1007/s11434-016-1060-8},
  url		= {https://www.sciencedirect.com/science/article/pii/S2095927316301347},
  author	= {Zhentang Zhao and Chao Feng and Jianhui Chen and Zhen
		  Wang}
}

@Article{	  Zhao:2017ood,
  author	= "Zhao, Zhen-Tang and Feng, Chao and Zhang, Kai-Qing",
  title		= "{Two-stage EEHG for coherent hard X-ray generation based
		  on a superconducting linac}",
  doi		= "10.1007/s41365-017-0258-z",
  journal	= "Nucl. Sci. Tech.",
  volume	= "28",
  number	= "8",
  pages		= "117",
  year		= "2017"
}

@Article{	  Wan:2022het,
  author	= "Wan, Jun and Leng, Yongbin and Gao, Bo and Chen, Fangzhou
		  and Chen, Jie and Lai, Longwei and Zhou, Weimin and Xu,
		  Wenzhen",
  title		= "{Simulation of wire scanner for high repetition free
		  electron laser facilities}",
  doi		= "10.1016/j.nima.2021.166200",
  journal	= "Nucl. Instrum. Meth. A",
  volume	= "1026",
  pages		= "166200",
  year		= "2022"
}

@Article{	  Berlin:2018bsc,
  author	= "Berlin, Asher and Blinov, Nikita and Krnjaic, Gordan and
		  Schuster, Philip and Toro, Natalia",
  title		= "{Dark Matter, Millicharges, Axion and Scalar Particles,
		  Gauge Bosons, and Other New Physics with LDMX}",
  eprint	= "1807.01730",
  archiveprefix	= "arXiv",
  primaryclass	= "hep-ph",
  reportnumber	= "FERMILAB-PUB-18-310-A, SLAC-PUB-17297",
  doi		= "10.1103/PhysRevD.99.075001",
  journal	= "Phys. Rev. D",
  volume	= "99",
  number	= "7",
  pages		= "075001",
  year		= "2019"
}

@Article{	  Zhao:2024rig,
  author	= "Zhao, Zhentang and Ding, Hao",
  title		= "{Shanghai hard X-ray FEL facility progress status}",
  doi		= "10.18429/JACoW-IPAC2024-TUZN1",
  journal	= "JACoW",
  volume	= "IPAC2024",
  pages		= "TUZN1",
  year		= "2024"
}

@Article{	  Gninenko:2025aek,
  author	= "Gninenko, Sergei N. and Krasnikov, N. V. and Kuleshov,
		  Sergey and Lyubovitskij, Valery E. and Crivelli, P. and
		  Kirpichnikov, D. V. and Bueno, L. Molina and Zhevlakov,
		  Alexey S. and Sieber, H. and Voronchikhin, I. V.",
  title		= "{Probing millicharged particles with NA64$\mu $ and LDMX}",
  eprint	= "2505.04295",
  archiveprefix	= "arXiv",
  primaryclass	= "hep-ph",
  doi		= "10.1140/epjc/s10052-026-15307-w",
  journal	= "Eur. Phys. J. C",
  volume	= "86",
  number	= "2",
  pages		= "140",
  year		= "2026"
}

@Article{	  DarkSHINE:2022mak,
  author	= "Chen, Jing and others",
  collaboration	= "DarkSHINE",
  title		= "{Prospective study of light dark matter search with a
		  newly proposed DarkSHINE experiment}",
  doi		= "10.1007/s11433-022-1983-8",
  journal	= "Sci. China Phys. Mech. Astron.",
  volume	= "66",
  number	= "1",
  pages		= "211062",
  year		= "2023"
}

@Article{	  Li:2025nny,
  author	= "Li, Shu",
  collaboration	= "DarkSHINE",
  title		= "{DarkSHINE {\textemdash}{\textemdash} Search for Light
		  Dark Matter at the SHINE facility in Shanghai}",
  doi		= "10.22323/1.476.0728",
  journal	= "PoS",
  volume	= "ICHEP2024",
  pages		= "728",
  year		= "2025"
}

@InProceedings{	  Yang:2025yvl,
  author	= "Yang, Haijun",
  title		= "{DarkSHINE: Search for Light Dark Matter at the SHINE
		  Facility in Shanghai}",
  booktitle	= "{32nd International Symposium on Lepton Photon
		  Interactions at High Energies}: {Lepton-Photon 2025}",
  eprint	= "2512.13301",
  archiveprefix	= "arXiv",
  primaryclass	= "hep-ex",
  month		= "12",
  year		= "2025"
}

@Article{	  Davidson:2000hf,
  author	= "Davidson, Sacha and Hannestad, Steen and Raffelt, Georg",
  title		= "{Updated bounds on millicharged particles}",
  eprint	= "hep-ph/0001179",
  archiveprefix	= "arXiv",
  reportnumber	= "CERN-TH-99-384",
  doi		= "10.1088/1126-6708/2000/05/003",
  journal	= "JHEP",
  volume	= "05",
  pages		= "003",
  year		= "2000"
}

@Article{	  Jaeckel:2010ni,
  author	= "Jaeckel, Joerg and Ringwald, Andreas",
  title		= "{The Low-Energy Frontier of Particle Physics}",
  eprint	= "1002.0329",
  archiveprefix	= "arXiv",
  primaryclass	= "hep-ph",
  reportnumber	= "CPT-10-18, DESY-10-016, IPPP-10-09",
  doi		= "10.1146/annurev.nucl.012809.104433",
  journal	= "Ann. Rev. Nucl. Part. Sci.",
  volume	= "60",
  pages		= "405--437",
  year		= "2010"
}

@Book{		  Fabbrichesi:2020wbt,
  author	= "Fabbrichesi, Marco and Gabrielli, Emidio and Lanfranchi,
		  Gaia",
  title		= "{The Dark Photon}",
  eprint	= "2005.01515",
  archiveprefix	= "arXiv",
  primaryclass	= "hep-ph",
  doi		= "10.1007/978-3-030-62519-1",
  isbn		= "978-3-030-62518-4",
  publisher	= "SpringerBriefs in Physics",
  year		= "2021"
}

@Article{	  Lanfranchi:2020crw,
  author	= "Lanfranchi, Gaia and Pospelov, Maxim and Schuster, Philip",
  title		= "{The Search for Feebly Interacting Particles}",
  eprint	= "2011.02157",
  archiveprefix	= "arXiv",
  primaryclass	= "hep-ph",
  doi		= "10.1146/annurev-nucl-102419-055056",
  journal	= "Ann. Rev. Nucl. Part. Sci.",
  volume	= "71",
  pages		= "279--313",
  year		= "2021"
}

@Article{	  deMontigny:2023qft,
  author	= "de Montigny, Marc and Ouimet, Pierre-Philippe A. and
		  Pinfold, James and Shaa, Ameir and Staelens, Michael",
  title		= "{Minicharged particles at accelerators: progress and
		  prospects}",
  eprint	= "2307.07855",
  archiveprefix	= "arXiv",
  primaryclass	= "hep-ph",
  doi		= "10.1140/epjs/s11734-026-02362-3",
  journal	= "Eur. Phys. J. ST",
  volume	= "235",
  number	= "25",
  pages		= "5555--5571",
  year		= "2026"
}

@Article{	  Abu-Ajamieh:2026pjl,
  author	= "Abu-Ajamieh, Fayez and Mahmoud, Iyad",
  title		= "{Millicharged particles: a pedagogical review}",
  eprint	= "2612.41153",
  archiveprefix	= "arXiv",
  primaryclass	= "hep-ph",
  month		= "12",
  year		= "2026"
}

@Article{	  Essig:2024dpa,
  author	= "Essig, Rouven and Li, Peiran and Liu, Zhen and McDuffie,
		  Megan and Plestid, Ryan and Xu, Hailin",
  title		= "{Probing millicharged particles at an electron beam dump
		  with ultralow-threshold sensors}",
  eprint	= "2412.09652",
  archiveprefix	= "arXiv",
  primaryclass	= "hep-ph",
  doi		= "10.1007/JHEP04(2025)057",
  journal	= "JHEP",
  volume	= "04",
  pages		= "057",
  year		= "2025"
}

@Article{	  Schuster:2021mlr,
  author	= "Schuster, Philip and Toro, Natalia and Zhou, Kevin",
  title		= "{Probing invisible vector meson decays with the NA64 and
		  LDMX experiments}",
  eprint	= "2112.02104",
  archiveprefix	= "arXiv",
  primaryclass	= "hep-ph",
  reportnumber	= "SLAC-PUB-17635",
  doi		= "10.1103/PhysRevD.105.035036",
  journal	= "Phys. Rev. D",
  volume	= "105",
  number	= "3",
  pages		= "035036",
  year		= "2022"
}

@Article{	  DarkSHINE:2024guq,
  author	= "Chen, Jing and others",
  collaboration	= "DarkSHINE",
  title		= "{DarkSHINE Baseline Design Report: Physics Prospects and
		  Detector Technologies}",
  eprint	= "2411.09345",
  archiveprefix	= "arXiv",
  primaryclass	= "physics.ins-det",
  month		= "11",
  year		= "2024"
}

@Article{	  Gninenko:2018ter,
  author	= "Gninenko, S. N. and Kirpichnikov, D. V. and Krasnikov, N.
		  V.",
  title		= "{Probing millicharged particles with NA64 experiment at
		  CERN}",
  eprint	= "1810.06856",
  archiveprefix	= "arXiv",
  primaryclass	= "hep-ph",
  doi		= "10.1103/PhysRevD.100.035003",
  journal	= "Phys. Rev. D",
  volume	= "100",
  number	= "3",
  pages		= "035003",
  year		= "2019"
}

@Article{	  Du:2022hms,
  author	= "Du, Mingxuan and Fang, Rundong and Liu, Zuowei",
  title		= "{Millicharged particles from proton bremsstrahlung in the
		  atmosphere}",
  eprint	= "2211.11469",
  archiveprefix	= "arXiv",
  primaryclass	= "hep-ph",
  doi		= "10.1007/JHEP08(2024)174",
  journal	= "JHEP",
  volume	= "08",
  pages		= "174",
  year		= "2024"
}

@Article{	  Li:2024pcp,
  author	= "Li, Changqian and Liu, Zuowei and Lu, Wenxi and Ye,
		  Zicheng",
  title		= "{Low-energy supernova constraints on millicharged
		  particles}",
  eprint	= "2408.04953",
  archiveprefix	= "arXiv",
  primaryclass	= "hep-ph",
  doi		= "10.1007/JHEP07(2025)116",
  journal	= "JHEP",
  volume	= "07",
  pages		= "116",
  year		= "2025"
}

@Article{	  Liang:2021kgw,
  author	= "Liang, Jinhan and Liu, Zuowei and Yang, Lan",
  title		= "{Probing sub-GeV leptophilic dark matter at Belle II and
		  NA64}",
  eprint	= "2111.15533",
  archiveprefix	= "arXiv",
  primaryclass	= "hep-ph",
  doi		= "10.1007/JHEP05(2022)184",
  journal	= "JHEP",
  volume	= "05",
  pages		= "184",
  year		= "2022"
}

@Article{	  SENSEI:2023gie,
  author	= "Barak, Liron and others",
  collaboration	= "SENSEI",
  title		= "{Search by the SENSEI Experiment for Millicharged
		  Particles Produced in the NuMI Beam}",
  eprint	= "2305.04964",
  archiveprefix	= "arXiv",
  primaryclass	= "hep-ex",
  reportnumber	= "CALT-TH-2023-011, YITP-SB-2023-07,
		  FERMILAB-PUB-23-222-PPD",
  doi		= "10.1103/PhysRevLett.133.071801",
  journal	= "Phys. Rev. Lett.",
  volume	= "133",
  number	= "7",
  pages		= "071801",
  year		= "2024"
}

@Article{	  Feldman:2007wj,
  author	= "Feldman, Daniel and Liu, Zuowei and Nath, Pran",
  title		= "{The Stueckelberg Z-prime Extension with Kinetic Mixing
		  and Milli-Charged Dark Matter From the Hidden Sector}",
  eprint	= "hep-ph/0702123",
  archiveprefix	= "arXiv",
  doi		= "10.1103/PhysRevD.75.115001",
  journal	= "Phys. Rev. D",
  volume	= "75",
  pages		= "115001",
  year		= "2007"
}

@Article{	  Holdom:1985ag,
  author	= "Holdom, Bob",
  title		= "{Two U(1)'s and Epsilon Charge Shifts}",
  reportnumber	= "UTPT-85-30",
  doi		= "10.1016/0370-2693(86)91377-8",
  journal	= "Phys. Lett. B",
  volume	= "166",
  pages		= "196--198",
  year		= "1986"
}

@Article{	  Holdom:1986eq,
  author	= "Holdom, Bob",
  title		= "{Searching for $\epsilon$ Charges and a New U(1)}",
  reportnumber	= "UTPT-86-03",
  doi		= "10.1016/0370-2693(86)90470-3",
  journal	= "Phys. Lett. B",
  volume	= "178",
  pages		= "65--70",
  year		= "1986"
}

@Article{	  Foot:1991kb,
  author	= "Foot, Robert and He, Xiao-Gang",
  title		= "{Comment on Z Z-prime mixing in extended gauge theories}",
  reportnumber	= "CERN-TH-6081-91, SHEP-90-91-24",
  doi		= "10.1016/0370-2693(91)90901-2",
  journal	= "Phys. Lett. B",
  volume	= "267",
  pages		= "509--512",
  year		= "1991"
}

@Article{	  Kors:2004dx,
  author	= "Kors, Boris and Nath, Pran",
  title		= "{A Stueckelberg extension of the standard model}",
  eprint	= "hep-ph/0402047",
  archiveprefix	= "arXiv",
  reportnumber	= "MIT-CTP-3471, NUB-TH-3246",
  doi		= "10.1016/j.physletb.2004.02.051",
  journal	= "Phys. Lett. B",
  volume	= "586",
  pages		= "366--372",
  year		= "2004"
}

@Article{	  Cheung:2007ut,
  author	= "Cheung, Kingman and Yuan, Tzu-Chiang",
  title		= "{Hidden fermion as milli-charged dark matter in
		  Stueckelberg Z- prime model}",
  eprint	= "hep-ph/0701107",
  archiveprefix	= "arXiv",
  doi		= "10.1088/1126-6708/2007/03/120",
  journal	= "JHEP",
  volume	= "03",
  pages		= "120",
  year		= "2007"
}

@Article{	  Prinz:1998ua,
  author	= "Prinz, A. A. and others",
  title		= "{Search for millicharged particles at SLAC}",
  eprint	= "hep-ex/9804008",
  archiveprefix	= "arXiv",
  reportnumber	= "SLAC-PUB-7762",
  doi		= "10.1103/PhysRevLett.81.1175",
  journal	= "Phys. Rev. Lett.",
  volume	= "81",
  pages		= "1175--1178",
  year		= "1998"
}

@Article{	  ArgoNeuT:2019ckq,
  author	= "Acciarri, R. and others",
  collaboration	= "ArgoNeuT",
  title		= "{Improved Limits on Millicharged Particles Using the
		  ArgoNeuT Experiment at Fermilab}",
  eprint	= "1911.07996",
  archiveprefix	= "arXiv",
  primaryclass	= "hep-ex",
  reportnumber	= "FERMILAB-PUB-19-582-ND",
  doi		= "10.1103/PhysRevLett.124.131801",
  journal	= "Phys. Rev. Lett.",
  volume	= "124",
  number	= "13",
  pages		= "131801",
  year		= "2020"
}

@Article{	  Magill:2018tbb,
  author	= "Magill, Gabriel and Plestid, Ryan and Pospelov, Maxim and
		  Tsai, Yu-Dai",
  title		= "{Millicharged particles in neutrino experiments}",
  eprint	= "1806.03310",
  archiveprefix	= "arXiv",
  primaryclass	= "hep-ph",
  reportnumber	= "FERMILAB-PUB-18-631-A",
  doi		= "10.1103/PhysRevLett.122.071801",
  journal	= "Phys. Rev. Lett.",
  volume	= "122",
  number	= "7",
  pages		= "071801",
  year		= "2019"
}

@Article{	  Marocco:2020dqu,
  author	= "Marocco, Giacomo and Sarkar, Subir",
  title		= "{Blast from the past: Constraints on the dark sector from
		  the BEBC WA66 beam dump experiment}",
  eprint	= "2011.08153",
  archiveprefix	= "arXiv",
  primaryclass	= "hep-ph",
  doi		= "10.21468/SciPostPhys.10.2.043",
  journal	= "SciPost Phys.",
  volume	= "10",
  number	= "2",
  pages		= "043",
  year		= "2021"
}

@Article{	  ParticleDataGroup:2024cfk,
  author	= "Navas, S. and others",
  collaboration	= "Particle Data Group",
  title		= "{Review of particle physics}",
  doi		= "10.1103/PhysRevD.110.030001",
  journal	= "Phys. Rev. D",
  volume	= "110",
  number	= "3",
  pages		= "030001",
  year		= "2024"
}

@Article{	  Arefyeva:2022eba,
  author	= "Arefyeva, Nataliya and Gninenko, Sergei and Gorbunov,
		  Dmitry and Kirpichnikov, Dmitry",
  title		= "{Passage of millicharged particles in the electron
		  beam-dump: Refining constraints from SLACmQ and estimating
		  sensitivity of NA64e}",
  eprint	= "2204.03984",
  archiveprefix	= "arXiv",
  primaryclass	= "hep-ph",
  reportnumber	= "INR-TH-2022-008",
  doi		= "10.1103/PhysRevD.106.035029",
  journal	= "Phys. Rev. D",
  volume	= "106",
  number	= "3",
  pages		= "035029",
  year		= "2022"
}

@Article{	  Liu:2016mqv,
  author	= "Liu, Yu-Sheng and McKeen, David and Miller, Gerald A.",
  title		= {{Validity of the Weizs{\"a}cker-Williams approximation and
		  the analysis of beam dump experiments: Production of a new
		  scalar boson}},
  eprint	= "1609.06781",
  archiveprefix	= "arXiv",
  primaryclass	= "hep-ph",
  doi		= "10.1103/PhysRevD.95.036010",
  journal	= "Phys. Rev. D",
  volume	= "95",
  number	= "3",
  pages		= "036010",
  year		= "2017"
}

@Article{	  Liu:2017htz,
  author	= "Liu, Yu-Sheng and Miller, Gerald A.",
  title		= {{Validity of the Weizs{\"a}cker-Williams approximation and
		  the analysis of beam dump experiments: Production of an
		  axion, a dark photon, or a new axial-vector boson}},
  eprint	= "1705.01633",
  archiveprefix	= "arXiv",
  primaryclass	= "hep-ph",
  reportnumber	= "NT@UW-17-05",
  doi		= "10.1103/PhysRevD.96.016004",
  journal	= "Phys. Rev. D",
  volume	= "96",
  number	= "1",
  pages		= "016004",
  year		= "2017"
}

@Article{	  Bjorken:2009mm,
  author	= "Bjorken, James D. and Essig, Rouven and Schuster, Philip
		  and Toro, Natalia",
  title		= "{New Fixed-Target Experiments to Search for Dark Gauge
		  Forces}",
  eprint	= "0906.0580",
  archiveprefix	= "arXiv",
  primaryclass	= "hep-ph",
  reportnumber	= "SLAC-PUB-13650, SU-ITP-09-22",
  doi		= "10.1103/PhysRevD.80.075018",
  journal	= "Phys. Rev. D",
  volume	= "80",
  pages		= "075018",
  year		= "2009"
}

@Article{	  DarkSHINE:2024nvb,
  author	= "Zhao, Zhi-Yu and others",
  collaboration	= "DarkSHINE",
  title		= "{Design of a LYSO crystal electromagnetic calorimeter for
		  dark photon detection in the DarkSHINE experiment}",
  eprint	= "2407.17800",
  archiveprefix	= "arXiv",
  primaryclass	= "physics.ins-det",
  doi		= "10.1007/s41365-024-01618-8",
  journal	= "Nucl. Sci. Tech.",
  volume	= "36",
  number	= "3",
  pages		= "41",
  year		= "2025"
}

@Article{	  Laget:2000gj,
  author	= "Laget, J. M.",
  title		= "{Photoproduction of vector mesons at large transfer}",
  eprint	= "hep-ph/0003213",
  archiveprefix	= "arXiv",
  reportnumber	= "DAPNIA-SPHN-00-15",
  doi		= "10.1016/S0370-2693(00)00945-X",
  journal	= "Phys. Lett. B",
  volume	= "489",
  pages		= "313--318",
  year		= "2000"
}

@Article{	  Bauer:1977iq,
  author	= "Bauer, T. H. and Spital, R. D. and Yennie, D. R. and
		  Pipkin, F. M.",
  title		= "{The Hadronic Properties of the Photon in High-Energy
		  Interactions}",
  reportnumber	= "PRINT-77-0549 (HARVARD)",
  doi		= "10.1103/RevModPhys.50.261",
  journal	= "Rev. Mod. Phys.",
  volume	= "50",
  pages		= "261",
  year		= "1978",
  note		= "[Erratum: Rev.Mod.Phys. 51, 407 (1979)]"
}

@Article{	  CLAS:2001zxv,
  author	= "Battaglieri, M. and others",
  collaboration	= "CLAS",
  title		= "{Photoproduction of the rho0 meson on the proton at large
		  momentum transfer}",
  eprint	= "hep-ex/0107028",
  archiveprefix	= "arXiv",
  reportnumber	= "JLAB-PHY-01-104",
  doi		= "10.1103/PhysRevLett.87.172002",
  journal	= "Phys. Rev. Lett.",
  volume	= "87",
  pages		= "172002",
  year		= "2001"
}

@Article{	  CLAS:2002cdi,
  author	= "Battaglieri, M. and others",
  collaboration	= "CLAS",
  title		= "{Photoproduction of the omega meson on the proton at large
		  momentum transfer}",
  eprint	= "hep-ex/0210023",
  archiveprefix	= "arXiv",
  reportnumber	= "JLAB-PHY-03-04",
  doi		= "10.1103/PhysRevLett.90.022002",
  journal	= "Phys. Rev. Lett.",
  volume	= "90",
  pages		= "022002",
  year		= "2003"
}

@Article{	  CLAS:2013jlg,
  author	= "Seraydaryan, H. and others",
  collaboration	= "CLAS",
  title		= "{$\phi$-meson photoproduction on Hydrogen in the neutral
		  decay mode}",
  eprint	= "1308.1363",
  archiveprefix	= "arXiv",
  primaryclass	= "hep-ex",
  reportnumber	= "JLAB-PHY-13-1769",
  doi		= "10.1103/PhysRevC.89.055206",
  journal	= "Phys. Rev. C",
  volume	= "89",
  number	= "5",
  pages		= "055206",
  year		= "2014"
}

@Article{	  Dey:2014tfa,
  author	= "Dey, B. and Meyer, C. A. and Bellis, M. and Williams, M",
  collaboration	= "CLAS",
  title		= "{Data analysis techniques, differential cross sections,
		  and spin density matrix elements for the reaction $\gamma p
		  \rightarrow \phi p$}",
  eprint	= "1403.2110",
  archiveprefix	= "arXiv",
  primaryclass	= "nucl-ex",
  doi		= "10.1103/PhysRevC.89.055208",
  journal	= "Phys. Rev. C",
  volume	= "89",
  number	= "5",
  pages		= "055208",
  year		= "2014",
  note		= "[Addendum: Phys.Rev.C 90, 019901 (2014)]"
}

@Article{	  Chudakov:2015msa,
  author	= "Chudakov, E. and Gevorkyan, S. and Somov, A.",
  title		= "{Photoproduction of $\omega$ mesons off nuclei and impact
		  of polarization on the meson-nucleon interaction}",
  eprint	= "1508.00422",
  archiveprefix	= "arXiv",
  primaryclass	= "hep-ph",
  reportnumber	= "JLAB-PHY-15-2141",
  doi		= "10.1103/PhysRevC.93.015203",
  journal	= "Phys. Rev. C",
  volume	= "93",
  number	= "1",
  pages		= "015203",
  year		= "2016"
}

@PhDThesis{	  Effenberger:1999wlg,
  author	= "Effenberger, Martin",
  title		= "{Eigenschaften von Hadronen in Kernmaterie in einem
		  vereinheitlichten Transportmodell}",
  school	= "Giessen U.",
  year		= "1999"
}

@Article{	  Alcott:2025rxn,
  author	= "Alcott, S. and others",
  title		= "{Search for Millicharged Particles in Proton-Proton
		  Collisions at s=13.6{\,}{\,}TeV}",
  eprint	= "2506.02251",
  archiveprefix	= "arXiv",
  primaryclass	= "hep-ex",
  reportnumber	= "CERN-EP-2025-120",
  doi		= "10.1103/rtp1-679h",
  journal	= "Phys. Rev. Lett.",
  volume	= "135",
  number	= "12",
  pages		= "121802",
  year		= "2025"
}
\bibliographystyle{utphys28mod}

\end{document}